# Planar-Chiral *d*-Wave Altermagnetism

Yifan Li,[1,2,‡] Yixuan Che,[4,‡] Haifeng Lv,[3,†] Xiaojun Wu,[1,2,3,*] and Jinlong Yang[1,2,3]

[1] Hefei National Research Center for Physical Sciences at the Microscale, School of Emerging Technology, University of Science and Technology of China, Hefei, Anhui 230026, China
[2] Hefei National Laboratory, University of Science and Technology of China, Hefei, Anhui 230088, China
[3] State Key Laboratory of Precision and Intelligent Chemistry, School of Chemistry and Materials Science, University of Science and Technology of China, Hefei, Anhui 230026, China
[4] Chair of Theoretical Chemistry, Technische Universität Dresden, 01062 Dresden, Germany

The fourfold spin-group symmetry of *d*-wave altermagnet enforces alternating signs of the nonrelativistic spin splitting but does not fix the nodal directions. We show that planar chirality removes the additional symmetries that pin the nodes to high-symmetry directions, allowing the two *d*-wave harmonics to mix. A two-dimensional (2D) eight-band tight-binding model for the plane perpendicular to the fourfold axis exhibits curved spin-degeneracy lines and four symmetry-related configurations labeled by planar handedness $\chi$ and exchange configuration $\eta$. Reversing the handedness reflects the nodal texture, whereas time reversal changes the sign of the splitting without altering its zeros. First-principles calculations identify a 2D phenalenyl-based covalent network, $PLY_4$-TOP, as a candidate planar-chiral altermagnet. The electron-doped network exhibits chirality-dependent spin transport, with the four states distinguished by their longitudinal and transverse spin conductivities. Planar chirality thus controls the geometry of the spin splitting separately from its overall sign reversal.

**Introduction.** Altermagnets are compensated collinear magnets characterized by zero net magnetization and momentum-dependent nonrelativistic spin splitting [1-3]. In contrast to conventional collinear antiferromagnets with opposite-spin sublattices related by translations or inversion, altermagnets have sublattices interchanged by other crystal operations, such as rotations or reflections [4-20]. In the absence of spin-orbit coupling (SOC), these operations, combined with a spin rotation, constrain the exchange-induced spin splitting to characteristic *d*-, *g*-, or *i*-wave symmetry classes [21-23]. Spin-resolved measurements in MnTe [24] and CrSb [25-27] have revealed the characteristic momentum-dependent spin splitting of altermagnets.

Stacking [28-30], twisting [31], ferroelectric distortions [32,33], sliding [34] and antiferroaxial counterrotations [35] have been explored as ways to generate, tune, or reverse altermagnetic spin splitting. In *d*-wave altermagnets, strong hopping anisotropy can give rise to spin-axis dynamic locking, with charge-to-spin conversion predicted to reach 100% in the ideal limit [36]. Structural chirality arising from helical chains has also been shown to control the sign of *g*-wave spin splitting and the associated magnetoelectric and transport responses [37]. A distinct feature of the splitting is the geometry of the spin-degeneracy lines separating regions of opposite sign [38-41]. A global sign reversal leaves this nodal geometry unchanged, making it a distinct target for structural control [42]. Planar chirality, which can arise from handed arrangements of achiral units or from intrinsically planar-chiral building blocks [43-46], offers a possible route to such control.

In this letter, we show how planar chirality reshapes the nodal geometry of *d*-wave altermagnet while preserving the fourfold sign reversal. Breaking the additional line-reflection symmetries while retaining $[C_2||\mathcal{R}_4]$ ($\mathcal{R}_4 = C_4$ or $S_4$) allows the $d_{x^2-y^2}$ and $d_{xy}$ harmonics to coexist. We construct a two-dimensional (2D) eight-band tight-binding (TB) model for the plane perpendicular to the fourfold axis. The model yields four symmetry-related configurations labeled by planar handedness $\chi$ and exchange configuration $\eta$. Without SOC, a handedness-reversing spatial operation reflects the nodal pattern at fixed spin labels, whereas time reversal $\mathcal{T}$ reverses the splitting at fixed nodal geometry. Using first-principles calculations, we propose a 2D phenalenyl-based covalent network, $PLY_4$-TOP, as a candidate realization. The distinct symmetry transformations give rise to multistate spin transport, allowing all four configurations to be distinguished through their longitudinal and transverse spin conductivities. These results establish planar chirality as a structural degree of freedom for tailoring *d*-wave nodal geometry independently of spin-polarization reversal.

[‡]*These authors contributed equally to this work.*
[*]*Contact author: xjwu@ustc.edu.cn*
[†]*Contact author: hflv@ustc.edu.cn*

***Symmetry analysis.*** FIG. 1 illustrates the symmetry reduction underlying planar-chiral *d*-wave altermagnetism. Consider a compensated collinear magnet whose opposite-spin sublattices are interchanged by $\mathcal{R}_4 = C_4$ or $S_4$. In the absence of SOC, the corresponding spin-group operation is $[C_2||\mathcal{R}_4]$, where $C_2$ denotes a twofold spin rotation about an axis perpendicular to the Néel vector.

We take the fourfold axis along $z$ and consider momenta $\boldsymbol{k} = (k_x, k_y)$ in the 2D Brillouin zone (BZ) or in the $k_z=0$ plane of a 3D crystal. In this plane, $\mathcal{R}_4$ act identically on momentum. The band-resolved spin splitting $\Delta_n(\boldsymbol{k}) = E_{n\uparrow}(\boldsymbol{k}) - E_{n\downarrow}(\boldsymbol{k})$ then satisfies

$$\Delta_n(\mathcal{R}_4\boldsymbol{k}) = -\Delta_n(\boldsymbol{k}), \quad \Delta_n(-\boldsymbol{k}) = \Delta_n(\boldsymbol{k}) \qquad 1$$

The second relation follows from $\mathcal{R}_4^2\boldsymbol{k} = -\boldsymbol{k}$ in this plane. By continuity, the sign reversal under a quarter turn requires nodes between regions of opposite spin splitting. The fourfold symmetry alone, however, does not fix their directions [Sec. 2(a) of the Supplemental Material (SM)].

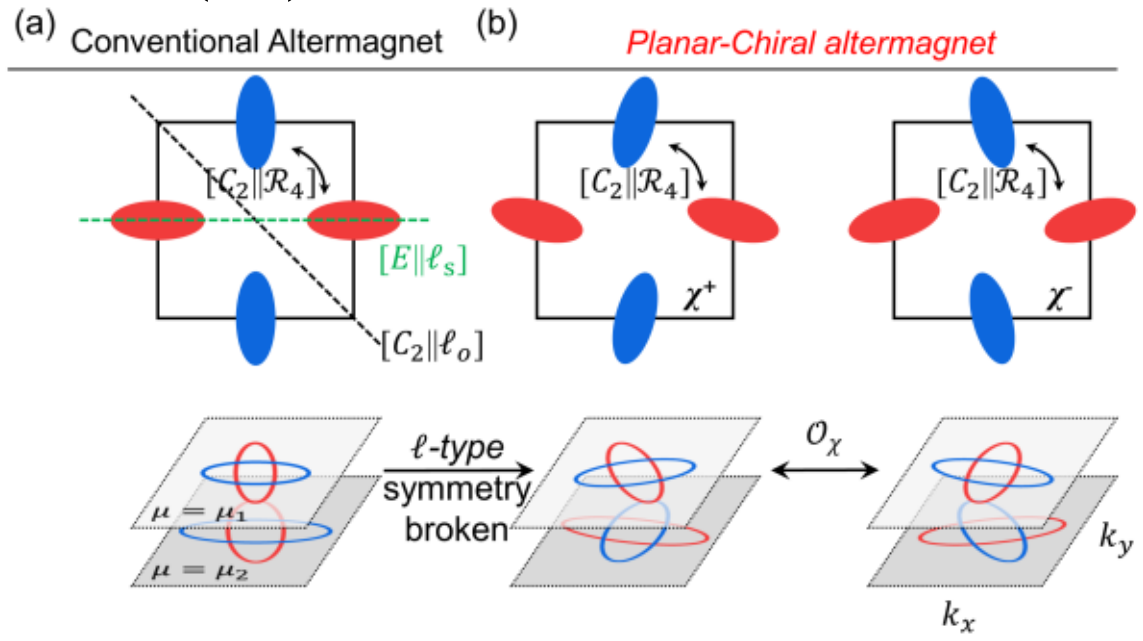

FIG. 1. Symmetry of planar-chiral *d*-wave altermagnetism. Upper panels show real-space spin configurations and symmetry operations. Lower panels show spin-resolved Fermi contours at selected chemical potentials $\mu$. The operation $[C_2||\mathcal{R}_4]$ is retained throughout. Red and blue denote opposite spin channels. (a) In the achiral configuration shown, additional $\ell$-type symmetries pin the spin-degeneracy lines to $k_x = \pm k_y$. (b) Breaking the $\ell$-type symmetries gives two planar enantiomers ($\chi^{\pm}$) related by a chirality-reversing spatial operation $\mathcal{O}_\chi \in \{M_x, M_y, C_{2x}, C_{2y}\}$. Their spin-resolved contours intersect at generic momenta. Varying $\mu$ selects different intersections along the nodal lines.

In the achiral lattice [FIG. 1(a)], additional spatial symmetries pin the spin-degeneracy lines to high-symmetry directions. These include the axial mirrors $M_x$ and $M_y$, the diagonal mirrors $M_{xy}$ and $M_{x\bar{y}}$, and the corresponding in-plane twofold rotations. All these operations act as line reflections in the 2D BZ and are collectively denoted by $\ell$. We denote by $\ell_s$ an operation that preserves each magnetic sublattice and by $\ell_o$ one that interchanges the opposite-spin sublattices. The spin-group operations $[E||\ell_s]$ and $[C_2||\ell_o]$ preserve and reverse the sign of the spin splitting, respectively. The splitting therefore vanishes along any line left pointwise invariant by $\ell_o$ modulo a reciprocal-lattice vector. When the diagonal reflections interchange the opposite-spin sublattices, the spin-degeneracy lines are pinned to $k_x = \pm k_y$. When the axial reflections interchange them, the nodes instead lie along $k_x = 0$ and $k_y = 0$. The two classes of operations are related by $\ell_o = \mathcal{R}_4\ell_s$, up to a lattice translation [Sec. 2(b) in SM].

The fourfold operation fixes only isolated momenta in this plane. Removing the $\ell$ -type symmetries while preserving $[C_2||\mathcal{R}_4]$ thus releases the nodal lines from high-symmetry directions [FIG. 1(b)]. FIG. S1 illustrates two structural routes to this symmetry reduction through handed arrangements of achiral units or the assembly of intrinsically planar-chiral building blocks.

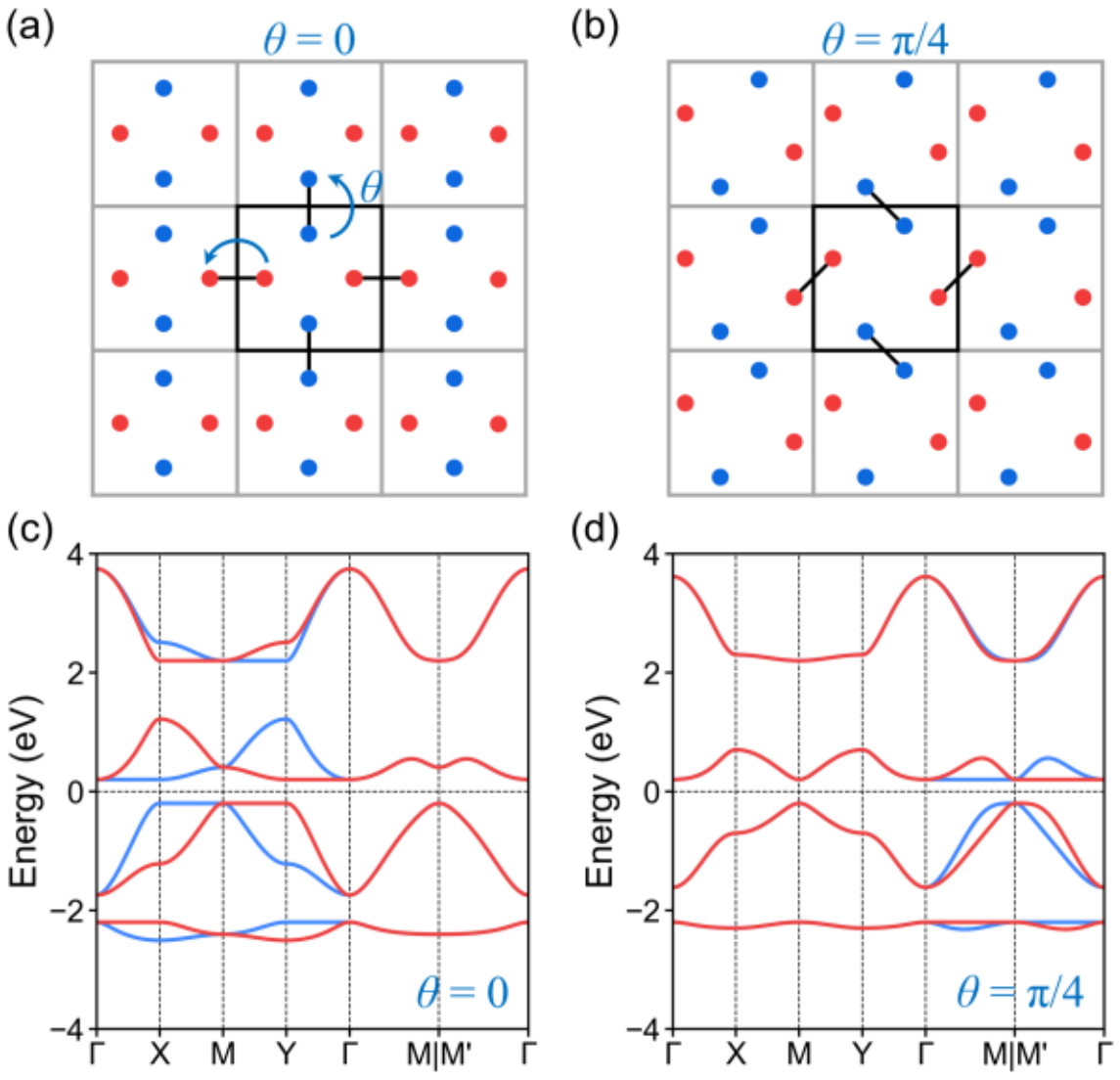

FIG. 2. Two inequivalent achiral limits of the eight-band TB model. (a,b) Lattices at $\theta = 0$ and $\pi/4$, respectively. The black square encloses a unit cell with two perpendicular dimers carrying opposite exchange polarizations (red and blue). The angle $\theta$ is the collective counterclockwise rotation from (a), viewed along +z. (c,d) Spin-resolved band structures at $\theta = \pi/4$, respectively. Red and blue curves denote two spin channels.

***Tight-binding model.*** To examine how planar chirality reshapes the nodal geometry, we construct the eight-band TB model shown in FIG. 2. Each unit cell contains two mutually perpendicular dimers with opposite exchange polarizations and two orbitals per dimer. Both dimers rotate counterclockwise by the same angle $\theta$. In the basis $|\tau, \rho, s\rangle$, the Hamiltonian ($\mathcal{H}$) is

$$\mathcal{H}(\boldsymbol{k}, \theta) = h_0(\mathrm{k}, \theta) \otimes s_0 + J\tau_z \otimes \rho_0 \otimes s_z \qquad 2$$

where $\tau_i$, $\rho_i$, and $s_i$ are the identity and Pauli matrices in the dimer, orbital, and spin subspaces, respectively. The spin-independent term $h_0 = \mathcal{H}_{\text{intra}} + \mathcal{H}_{\text{inter}}$ comprises spin-independent intra- and inter-dimer hopping, both of which depend on $\boldsymbol{k}$ and $\theta$. Their amplitudes depend on bond length, so rotation changes the splitting through the hopping geometry at fixed staggered exchange energy $J$. The model preserves $[C_2 \| \mathcal{R}_4]$ for every $\theta$, whereas the additional $\ell$-type symmetries exist only at the achiral angles $\theta = m\pi/4$, with $m \in \mathbb{Z}$ [Sec. 3 of the SM].

FIGs. 2(a) and 2(b) show the two inequivalent achiral limits. At $\theta = 0$, the axial reflections preserve each magnetic sublattice ($\ell_s$), whereas the diagonal reflections interchange them ($\ell_o$), pinning the spin-degeneracy lines to $k_x = \pm k_y$ [Fig. 2(c)]. At $\theta = \pi/4$, the reflections exchange roles, and the spin-degeneracy lines lie along $k_x = 0$ and $k_y = 0$ [FIG. 2(d)].

Near the BZ center $\Gamma$, even momentum parity excludes odd powers of momentum, while the $[C_2 \| \mathcal{R}_4]$ excludes the constant and isotropic quadratic terms. The leading symmetry-allowed spin splitting takes the form

$$\Delta_n(\boldsymbol{k}) = a_n(\theta)\left(k_x^2 - k_y^2\right) + b_n(\theta)k_x k_y + O(k^4) \quad 3$$

where $a_n$ and $b_n$ are coefficients of the $d_{x^2-y^2}$ and $d_{xy}$ harmonics, respectively. The additional $\ell$ symmetries impose $b_n = 0$ at $\theta = 0$ and $a_n = 0$ at $\theta = \pi/4$. At generic angles both components are allowed. For a nonzero quadratic contribution, the nodal directions near $\Gamma$ are rotated from the diagonals by $\alpha_n/2$, where $\alpha_n = arg(a_n + ib_n/2)$. Higher-order terms can change the relative weights of the two harmonics with distance from $\Gamma$, causing the nodal lines to bend [Sec. 2(c) of the SM]. For a fixed band and Hamiltonian, varying $\mu$ selects intersection of the Fermi contours with nodal lines, which remain fixed [FIG. 1 and FIG. S7].

***Handedness and exchange reversal.*** FIG. 3 shows the spin-resolved bands and momentum-space spin-splitting textures at $\theta = \pi/6$, $\pi/3$, $2\pi/3$ and $5\pi/6$. We normalize the spin splitting of band $n$ by its maximum absolute value over the BZ,

$$\tilde{\Delta}_{n,\theta}(\boldsymbol{k}) = \frac{\Delta_{n,\theta}(\boldsymbol{k})}{max_{q \in BZ}\left|\Delta_{n,\theta}(\boldsymbol{q})\right|} \quad 4$$

At $\theta \neq m\pi/4$, spin splitting is allowed along conventional high-symmetry paths away from symmetry-enforced degeneracies. The TB model captures curved spin-degeneracy lines that deviate from high-symmetry directions. FIGs S3–S5 show how the lattice, bands, and nodal textures evolve with $\theta$.

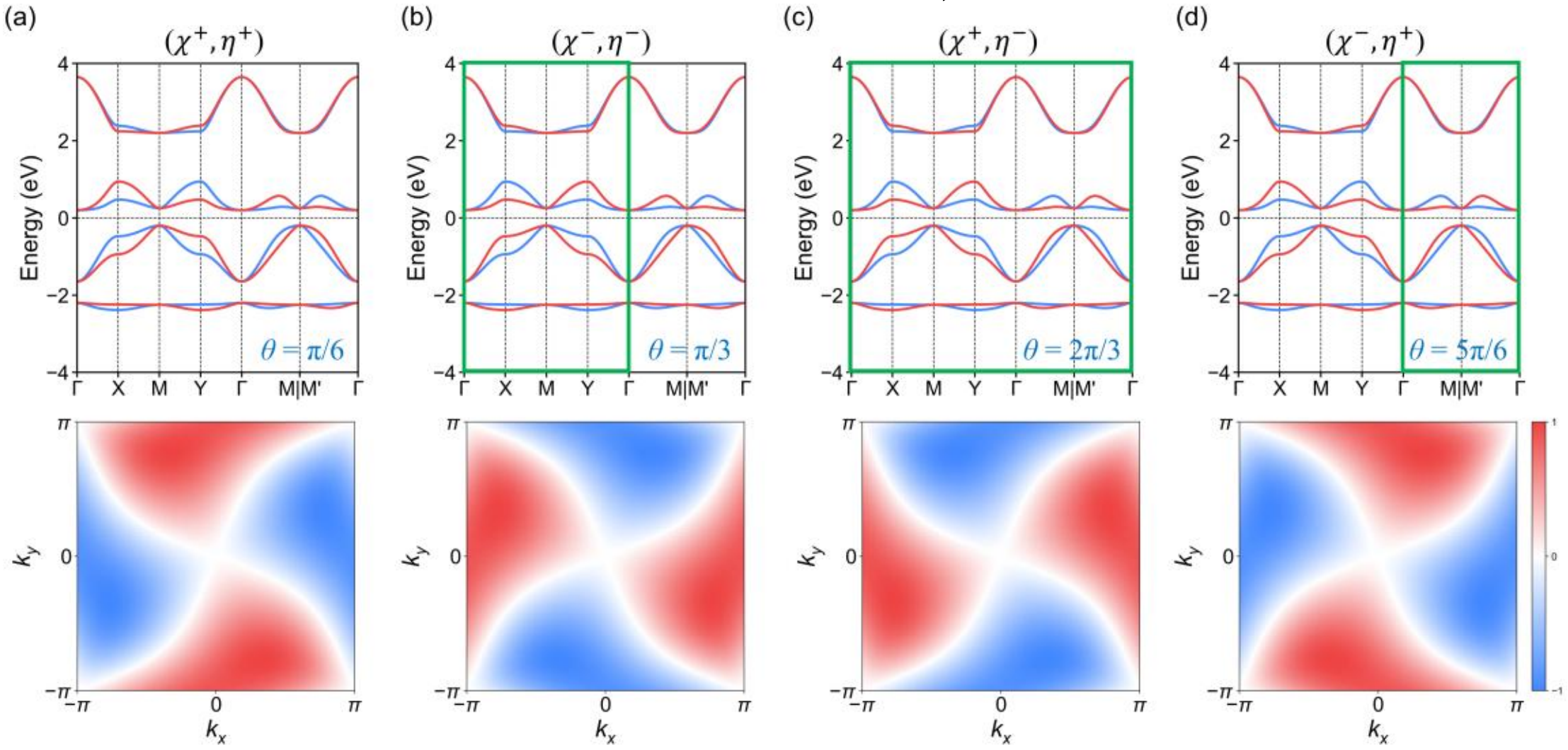

FIG. 3. Spin splitting and symmetry-related configurations. (a-d) Spin-resolved band structures (top) and normalized splitting of the second band (bottom) at $\theta = \pi/6$, $\pi/3$, $2\pi/3$ and $5\pi/6$, respectively. Red and blue bands denote opposite spin channels (top) and opposite signs of the splitting (bottom); white marks zero splitting. Chirality reversal relates (a) to (d) and (b) to (c); time reversal relates (a) to (c) and (b) to (d). Green boxes highlight changes in spin-band ordering along the indicated paths.

The four configurations in FIG. 3 are distinguished by two binary indices, the planar handedness $\chi$ and the exchange configuration $\eta$. In the present angular parametrization, the planar handedness is $\chi = sgn[sin4\theta]$, with $\chi = \pm 1$ (denoted by $\chi^{\pm}$) labels the two enantiomers and $\chi = 0$ at the achiral angles $\theta = m\pi/4$. The exchange index $\eta = \pm 1$ (denoted by $\eta^{\pm}$) specifies the spin polarization on a fixed reference sublattice. From a reference configuration $(\chi^+, \eta^+)$ at $0 < \theta_0 < \pi/4$, handedness reversal and time reversal generate the other three configurations. All four configu-rations are symmetry related and energetically degenerate in the isolated model [Sec. 2(d) and FIG. S6 of the SM].

The chirality-reversing spatial operation $\mathcal{O}_\chi$ maps $\theta_0$ to $\pi - \theta_0$, reversing $\chi$ at fixed $\eta$. $\mathcal{T}$ reverses $\eta$ while leaving $\chi$ and atomic positions unchanged. In the model, the time-reversed configuration corresponds to $\theta_0 + \pi/2$ upon exchanging the dimer assignments and restoring the reference unit cell by a translation. Without SOC, the spin splitting transforms as

$$\begin{aligned} \Delta_n^{(\chi^-,\eta^+)}(\boldsymbol{k}) &= \Delta_n^{(\chi^+,\eta^+)}(\mathcal{O}_x^{-1}\boldsymbol{k}) \\ \Delta_n^{(\chi^+,\eta^-)}(\boldsymbol{k}) &= -\Delta_n^{(\chi^+,\eta^+)}(\boldsymbol{k}) \end{aligned} \tag{5}$$

where the second relation follows from the even momentum parity of the spin splitting.

Handedness reversal reflects the nodal texture while preserving the spin-channel labels at corresponding momenta [FIGs. 3(a, d) and 3(b, c)]. $\mathcal{T}$ preserves the nodal geometry and reverses the splitting throughout the BZ [FIGs. 3(a, c) and 3(b, d)]. In terms of Eq. 3, $\mathcal{O}_\chi$ reverses the sign of $b_n$ alone, whereas $\mathcal{T}$ changes the signs of both $a_n$ and $b_n$. A diagonal reflection such as $M_{xy}$ reverses both $\chi$ and $\eta$, and produces the same spin-splitting texture as $\mathcal{O}_\chi\mathcal{T}$ [FIGs. 3(a, b) and 3(c, d)].

***Material candidate and chirality-dependent spin transport.*** We propose a two-dimensional phenalenyl-based covalent network, $PLY_4$-TOP, assembled from intrinsically planar-chiral molecular units ($C_{64}H_{24}O_4$ per unit cell) [FIG. 4(a)]. The lowest-energy solution of the isolated molecular unit is a broken-symmetry open-shell singlet with alternating spin density on the four phenalenyl fragments [FIG. S8]. The periodic network lacks the additional $\ell$-type symmetries but retains $[C_2 \| S_4]$, which interchanges the opposite-spin sublattices [FIG. S9]. The altermagnetic configuration has the lowest energy among the configurations examined [TABLE S2 and FIG. S10 of the SM]. The two planar enantiomers and their time-reversed partners realize the four configurations discussed above.

Both enantiomers have a PBE0 band gap of 1.97 eV and exhibit spin splitting along conventional high-symmetry paths away from symmetry-enforced degeneracies [FIGs. 4(b) and 4(c)]. The operation $\mathcal{O}_\chi$ relates the two band structures without interchanging the spin channels. Wannier interpolation reproduces the PBE0 bands in the energy window relevant to transport [FIG. S12]. The nodal lines deviate more strongly from the diagonals near the conduction-band minimum than near the valence-band maximum [Fig. S14], motivating our focus on electron doping.

The altermagnetic state lies below the ferromagnetic and nonmagnetic states at all sampled doping levels from -0.5 to 0.5 electrons per unit cell [FIG. S13]. Varying $\mu$ changes the constant-energy contours of the fixed Wannier Hamiltonian [FIG. S15]. At a doping level of 0.15 electrons per unit cell, $\mathcal{O}_\chi$ approximately maps the spin-resolved Fermi contours of one enantiomer onto those of the other without exchanging spin labels [FIG. S16].

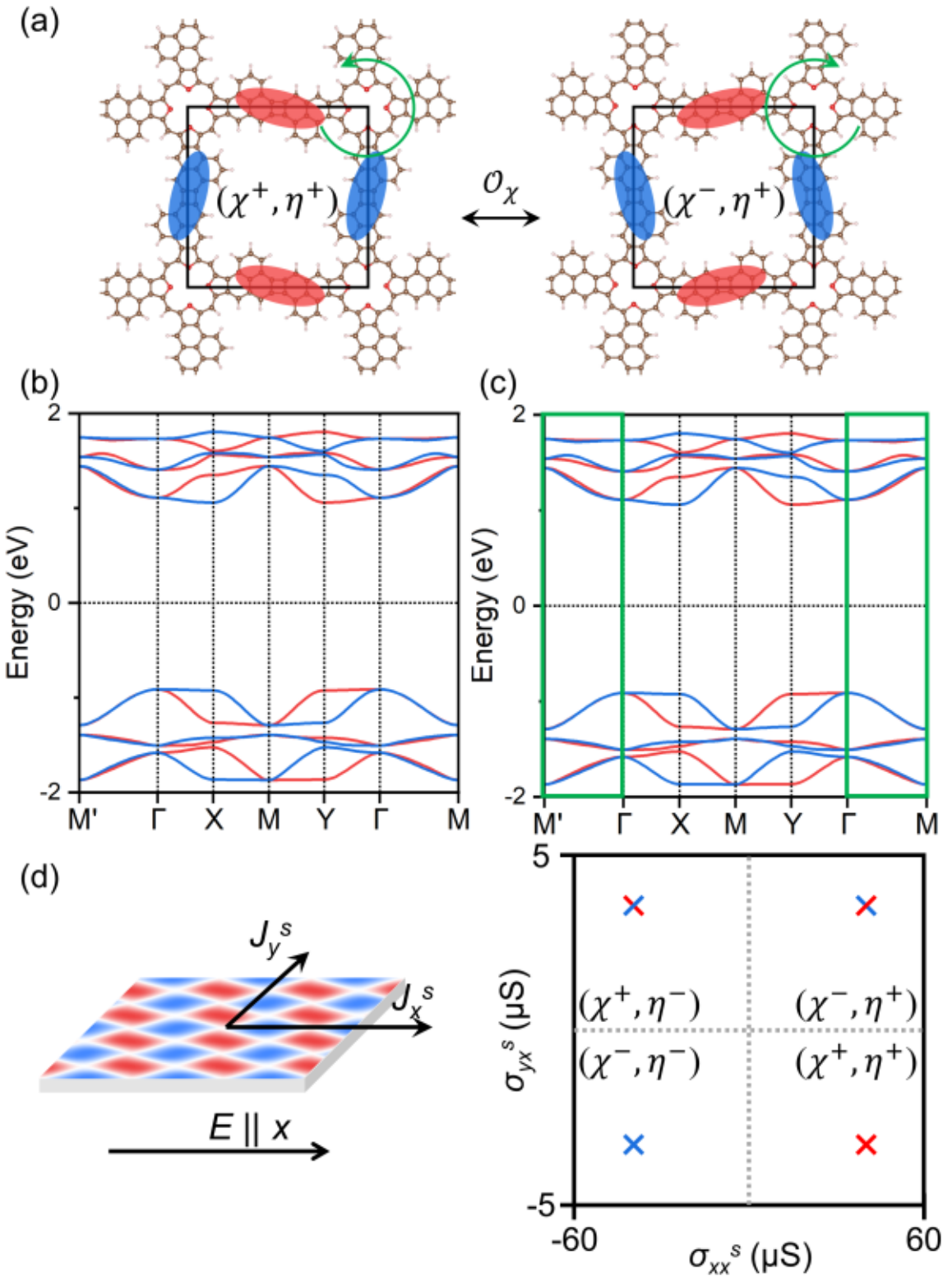

FIG. 4. Planar-chiral *d*-wave altermagnetism and spin transport in $PLY_4$-TOP. (a) Two enantiomers related by $\mathcal{O}_\chi$. Black squares mark the unit cells; red and blue denote opposite spin polarizations. (b, c) PBE0 spin-resolved bands of $(\chi^+,\eta^+)$ and $(\chi^-,\eta^+)$, respectively, with the Fermi level set to zero. (d) Longitudinal and transverse spin-currents components for an electric field along +x (left), and the four states in the $\left(\sigma_{xx}^{s,2D}, \sigma_{yx}^{s,2D}\right)$ plane (right). Crosses mark the conductivities; red and blue indicating $\eta = +1$ and $\eta = -1$, respectively.

We define the signed spin sheet conductivity as the difference of the spin-resolved charge conductivities. Within the constant-relaxation-time approximation, fourfold spin-group symmetry gives [Sec. 2(e) of the SM]

$$\sigma_{ij}^{s,2D} = \sigma_{ij}^{\uparrow,2D} - \sigma_{ij}^{\downarrow,2D} = \begin{pmatrix} \sigma_{xx}^{s,2D} & \sigma_{yx}^{s,2D} \\ \sigma_{yx}^{s,2D} & -\sigma_{xx}^{s,2D} \end{pmatrix}. \tag{6}$$

For an electric field along +*x*, the longitudinal and transverse components $\sigma_{xx}^{s,2D}$ and $\sigma_{yx}^{s,2D}$ transform like

$a_n$ and $b_n$ in Eq. 3, respectively. Reflection about either transport axis preserves the longitudinal component and reverses the transverse component, whereas time reversal reverses both. The transverse response arises from the symmetric off-diagonal component of the tensor and is finite without SOC.

For fixed collinear spin configurations, we use Fermi–Dirac occupations at $T = 100$ K and a constant relaxation time of $\tau = 10^{-14}$ s. The calculated pairs $\left(\sigma_{xx}^{s,2D}, \sigma_{yx}^{s,2D}\right)$ are $(39.1, -3.5)\ \mu S$ for $(\chi^+, \eta^+)$ and $(40.9, 3.66)\ \mu S$ for $(\chi^-, \eta^+)$. The approximately 5% differences in magnitude may arise from residual deviations from exact mirror equivalence in the relaxed structures and numerical interpolation. The angular dependence of the spin conductivities is shown in FIG. S17.

For fixed crystal and spin reference axes, the sign of $\sigma_{xx}^{s,2D}$ identifies the exchange configuration $\eta$ relative to the reference state. The ratio $\sigma_{yx}^{s,2D}/\sigma_{xx}^{s,2D}$ is approximately -0.0895 for $\chi^+$ and +0.0895 for $\chi^-$. This ratio changes sign under $\mathcal{O}_\chi$ and is invariant under $\mathcal{T}$. The $\sigma_{yx}^{s,2D}$ and $\sigma_{xx}^{s,2D}$ thus distinguish all four configurations [Fig. 4(d)].

The harmonic phonon spectrum exhibits a soft branch near $M$ with a minimum of about $41i$ $cm^{-1}$, associated with a collective deformation of the framework [FIG. S18]. *Ab initio* molecular dynamics (AIMD) trajectories of 5 ps at 300, 600, and 900 K preserves the network connectivity, with increasing out-of-plane corrugation at higher temperatures [FIGs. S19 and S20]. Classical Monte Carlo simulations of the isotropic Heisenberg model yield a broad specific-heat maximum near 170 K [FIG. S11]. These results support the structural robustness and finite-temperature magnetic ordering of the proposed planar-chiral altermagnetic framework.

***Conclusions.*** In summary, we establish planar chirality as a structural degree of freedom for controlling 2D *d*-wave altermagnetism. Preserving $[C_2 \| \mathcal{R}_4]$ while breaking the additional $\ell$-type symmetries permits mixing of the $d_{x^2-y^2}$ and $d_{xy}$ harmonics. Reversing the handedness reflects the nodal pattern, whereas time reversal reverses the sign of the spin splitting without altering its nodes. These distinct transformations are reflected in the longitudinal and transverse spin conductivities, whose signs distinguish all four configurations. Our tight-binding model and first-principles calculations for $PLY_4$-TOP establish a direct connection between structural handedness, the momentum-space geometry of spin splitting, and spin transport in compensated magnets.

## ACKNOWLEDGMENTS

The authors gratefully acknowledge the National Natural Science Foundation of China (Grants Nos. 22225301 and 22303092), the Innovation Program for Quantum Science and Technology (Grant No. 2021ZD0303302), the Fundamental Research Funds for the Central Universities (Grant Nos. WK2490000001 and WK2490000002), the USTC Bihe Youth Program for Interdisciplinary Innovation (Grant No. BH-202507), the National Advanced Talent Cultivation Center for Chemistry of USTC, the open research fund of Key Laboratory of Precision and Intelligent Chemistry, the robotic AI-Scientist platform of Chinese Academy of Sciences, and the Super Computer Center of USTCSCC and SCCAS.